\documentclass[twocolumn]{article}
\usepackage{preprint}
\usepackage[T1]{fontenc}
\usepackage{amsmath,amssymb,bm,graphicx,microtype}
\usepackage[numbers,square,sort&compress]{natbib}
\usepackage{xcolor,titlesec,titling}
\usepackage[colorlinks,linkcolor=blue!55!black,citecolor=blue!55!black,urlcolor=blue!55!black]{hyperref}
\titlespacing\section{0pt}{12pt plus 3pt minus 3pt}{3pt}
\titlespacing\subsection{0pt}{10pt plus 3pt minus 3pt}{2pt}
\newcommand{\aff}[1]{\textsuperscript{#1}}
\title{Experimental Demonstration of Quickest Optical Loss Change Detection with Squeezed Light}
\author{\normalsize\bfseries Xu Liu\aff{1}, Junjie Jin\aff{1}, Tao Wang\aff{1,2,3,*},
Jingzheng Huang\aff{1,2,3}, Peng Huang\aff{1,2,3}, and Guihua Zeng\aff{1,2,3,*}}
\date{\small
\aff{1}State Key Laboratory of Photonics and Communications, Center of Quantum Sensing and Information Processing,\\
Shanghai Jiao Tong University, Shanghai 200240, China\\
\aff{2}Shanghai Research Center for Quantum Sciences, Shanghai 201315, China\\
\aff{3}Hefei National Laboratory, Hefei 230088, China\\[4pt]
\aff{*}Correspondence: \href{mailto:tonystar@sjtu.edu.cn}{tonystar@sjtu.edu.cn} and
\href{mailto:ghzeng@sjtu.edu.cn}{ghzeng@sjtu.edu.cn}}
\begin{document}
\twocolumn[
\begin{@twocolumnfalse}
\maketitle
\thispagestyle{empty}
\begin{abstract}
Optical loss mixes vacuum fluctuations into squeezed light, providing
an additional signature of loss changes. Here we demonstrate sequential
loss-step detection using a displaced single-mode squeezed probe and
balanced homodyne detection. For a readily attainable source squeezing
of 2.34~dB, the ideal homodyne model predicts a 19\% reduction in
asymptotic detection delay relative to an equal-energy coherent probe
at matched false-alarm constraints. Since both probes exhibit comparable
mean shifts, we isolate the additional information carried by quadrature
noise. At matched incident power and under the same threshold calibration
rule, noise-only detection with a 1-MHz analysis bandwidth yields alarms
within 18.9~ms in all 50 squeezed-probe trials, compared with only 6 of
50 coherent-probe trials within 150~ms. Our model predicts that exploiting
a wider portion of the squeezing spectrum can further shorten the delay
at fixed squeezing. Consistent with this prediction, increasing the
analysis bandwidth from 1 to 3~MHz reduces the mean noise-only detection
delay by 27\%. These results highlight the usable squeezing bandwidth,
alongside the squeezing level, as a key resource for faster detection.
\end{abstract}
\vspace{0.35cm}
\end{@twocolumnfalse}
]
\section{Introduction}
A sudden increase in optical loss can signal a fault or a tap
in a fiber link \cite{Medard1998,Fok2011}. In-service reflectometry
\cite{Shim2012} and modulated continuous-variable monitoring signals
\cite{GongAlarm2020} provide ways to monitor such links. A sequential monitor must decide
when to raise an alarm from the measurements available so far.
Cumulative-sum (CUSUM) tests accumulate the log-likelihood ratio of
the post-change and pre-change models \cite{Page1954,Page1957}. Classical
quickest-detection theory relates the delay at low false-alarm rates
to the Kullback--Leibler divergence between the two measurement
distributions \cite{Lorden1971,Pollak1985,Moustakides1986}. Quantum probes
have been proposed to identify which links undergo a loss change in
optical networks \cite{Zheng2025}. A distinct task is to identify when
a quantum state changes in a sequence, studied theoretically
\cite{Sentis2017,Sentis2018} and demonstrated with single photons
\cite{Yu2018}. Quantum quickest detection extends the classical objective
of minimizing delay under a false-alarm constraint by allowing the
measurement of the incoming quantum states to be optimized alongside the
stopping rule \cite{Fanizza2023,John2025,GongGuha2025}. For a fixed receiver,
the choice of quantum probe changes the evidence available to the stopping rule.

Squeezed states of light have fluctuations below shot noise in one
quadrature \cite{Caves1981,Wu1986,Xiao1987,Aasi2013,Vahlbruch2016,Breitenbach1997}.
Optical loss mixes in vacuum fluctuations, driving the squeezed-quadrature
variance toward the vacuum level.
The sensitivity of quantum probes to loss has been studied in
transmittance estimation \cite{Monras2007,Adesso2009,Moreau2017,Nair2018,Gong2023}
and channel discrimination \cite{Invernizzi2011,Pirandola2011,Ortolano2021}.
Recently, Guha \emph{et al.} predicted that displaced squeezing with
homodyne readout can shorten the detection delay for an optical loss
step relative to coherent probing \cite{Guha2025}. This prediction
raises two questions: How much can readily attainable squeezing shorten
the detection delay? Can we reduce it further by using more of the
squeezing spectrum without increasing the squeezing level?

In this Letter, we compare a displaced single-mode squeezed probe and
a coherent probe at matched incident power using the same 6-dB loss
step and balanced homodyne detector. Noise-only CUSUM detection isolates
the variance response from the comparable mean voltage shifts.
We then examine how analysis bandwidth affects detection delay.
For the same 3-MHz band, we compare detection using the full-band noise
power with joint detection using the individual noise powers of three
nonoverlapping 1-MHz subbands.

\section{Theory}
\subsection{Sequential detection with homodyne readout}
\begin{figure}[t]
  \centering
  \includegraphics[width=\columnwidth]{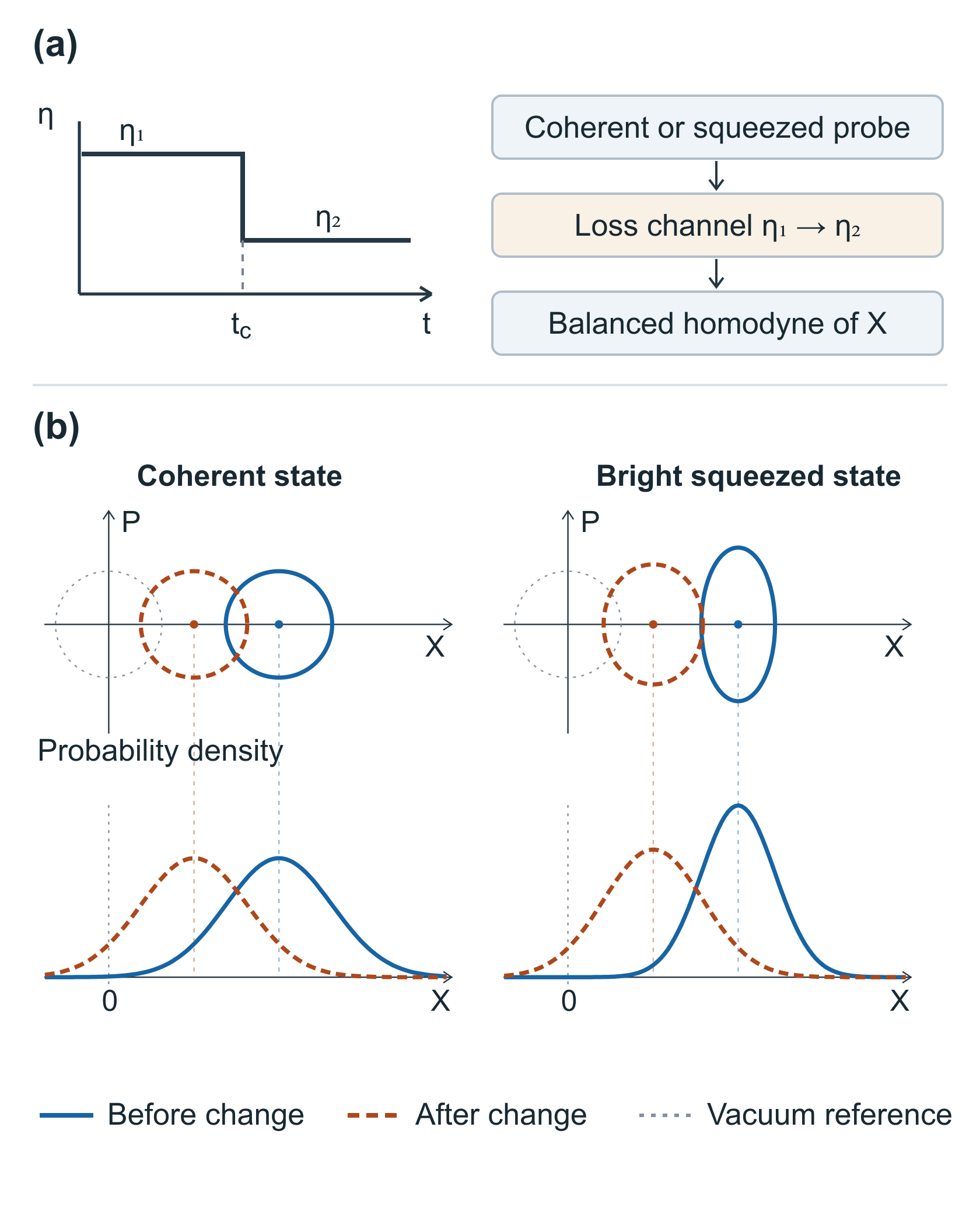}
  \caption{Principle of optical loss change detection.
  (a) Balanced homodyne detection of $X$ across a loss step
  ($\eta_1\to\eta_2$). (b) Schematic phase-space contours and
  corresponding $X$-quadrature distributions before and after the step.
  Gray dotted contours indicate vacuum.}
  \label{fig:loss-principle}
\end{figure}

As shown in Fig.~\ref{fig:loss-principle}, loss shifts both quadrature
means toward zero but raises only the squeezed-state variance toward
shot noise. We use the CUSUM framework of Ref.~\cite{Guha2025},
but compute log-likelihood ratios from fitted block-feature distributions
rather than directly from individual homodyne outcomes.
For our 6-dB loss step and a source squeezing of 2.34~dB,
the ideal homodyne model predicts an asymptotic detection delay about
19\% shorter for the squeezed probe than for an equal-energy coherent
probe under the same false-alarm constraint
(Fig.~\ref{fig:photon-surface} in Appendix~\ref{app:homodyne}).
We next examine how the detection information carried by
squeezed-quadrature noise scales with analysis bandwidth.

\subsection{Bandwidth and information rate}
We analyze the zero-mean noise component of the balanced homodyne
signal. In a block of duration $T$, the Fourier frequency spacing is
$1/T$. A positive-frequency band $\mathcal B$ of width $B$ away from dc
and Nyquist contains about $BT$ complex coefficients, or $M\simeq 2BT$
real sine and cosine components. Under each stationary regime, jointly
Gaussian components with diagonal covariance are independent.
In shot-noise units the ideal variance is
$v_j(f)=1+\eta_j[V_s(f)-1]$, where $V_s(f)$ is the input quadrature
variance spectrum and $\eta_j$ is the power transmittance before ($j=1$)
or after ($j=2$) the loss step. We define source squeezing before
any channel or detection loss as $S(f)=-10\log_{10}V_s(f)$ in dB.

Let $x_m$ be the $m$th real Fourier component and $v_{j,m}$ its variance
in regime $j$. For independent $x_m\sim\mathcal N(0,v_{j,m})$, the block
log-likelihood ratio is
\begin{equation}
 L_{\mathcal B}=\frac12\sum_{m\in\mathcal B}
 \left[\ln\frac{v_{1,m}}{v_{2,m}}+
 x_m^2\left(\frac1{v_{1,m}}-\frac1{v_{2,m}}\right)\right].
 \label{eq:band-llr}
\end{equation}
For flat variances $v_{j,m}=v_j$, the block log-likelihood ratio depends only on
the number of components and their squared-amplitude sum,
$E_{\mathcal B}=\sum_m x_m^2$, with $E_{\mathcal B}/v_j\sim\chi^2_M$.
The expected post-change log-likelihood ratio per component is
\begin{equation}
 d_m=\frac12\left[\frac{v_{2,m}}{v_{1,m}}-1-
 \ln\frac{v_{2,m}}{v_{1,m}}\right].
\end{equation}
In the pure-loss model, $d_m=0$ for an ideal coherent probe because
its quadrature variance is unchanged. For a squeezed component, a loss
increase raises the variance toward shot noise, giving $d_m>0$
(see Fig.~\ref{fig:squeezing-loss-kl} in Appendix~\ref{app:homodyne}).
Let $D_{\mathcal B}$ denote the Kullback--Leibler divergence of the
post-change block distribution from the pre-change block distribution.
For independent components, $D_{\mathcal B}=\sum_{m\in\mathcal B}d_m$.
Writing $d(f)$ for the KL divergence per real component at frequency $f$,
the information rate for independent, nonoverlapping blocks is
$\mathcal I_{\mathcal B}=D_{\mathcal B}/T\simeq 2\int_{\mathcal B}d(f)\,df$,
reducing to $2Bd$ when $d(f)=d$ throughout the band. For independent blocks,
at a given large pre-change average run length $\gamma$ (in blocks), the
leading-order optimal detection delay in blocks scales inversely with the
block KL divergence. Multiplying by the block duration $T$ gives
\begin{equation}
 \tau_{\min}^{(\mathrm{time})}
 \sim T\frac{\ln\gamma}{D_{\mathcal B}}
 =\frac{\ln\gamma}{\mathcal I_{\mathcal B}},
 \label{eq:bandwidth-delay}
\end{equation}
At matched $\gamma$, expanding the band reduces the asymptotic delay
only if the added components carry information about the loss step.
Added squeezed components can increase the information rate, whereas
shot-noise-limited components with $V_s(f)=1$ have $v_1(f)=v_2(f)$
and contribute no information.
Measured delays include the wait until a block closes.

If disjoint subbands $\mathcal B_q$ partition $\mathcal B$ and are
independent both before and after the loss step, the block KL divergence is
\begin{equation}
 D_{\mathcal B}=\sum_q D_{\mathcal B_q},
 \label{eq:partition}
\end{equation}
where $D_{\mathcal B_q}$ is the block KL divergence for subband $\mathcal B_q$.
Partitioning thus leaves the information rate and, at matched $\gamma$,
the leading-order asymptotic optimal delay unchanged.
If windowing or spectral leakage induces correlations, the KL divergence
must instead be evaluated from the joint distribution.

\begin{figure*}[t]
  \centering
  \includegraphics[width=\textwidth]{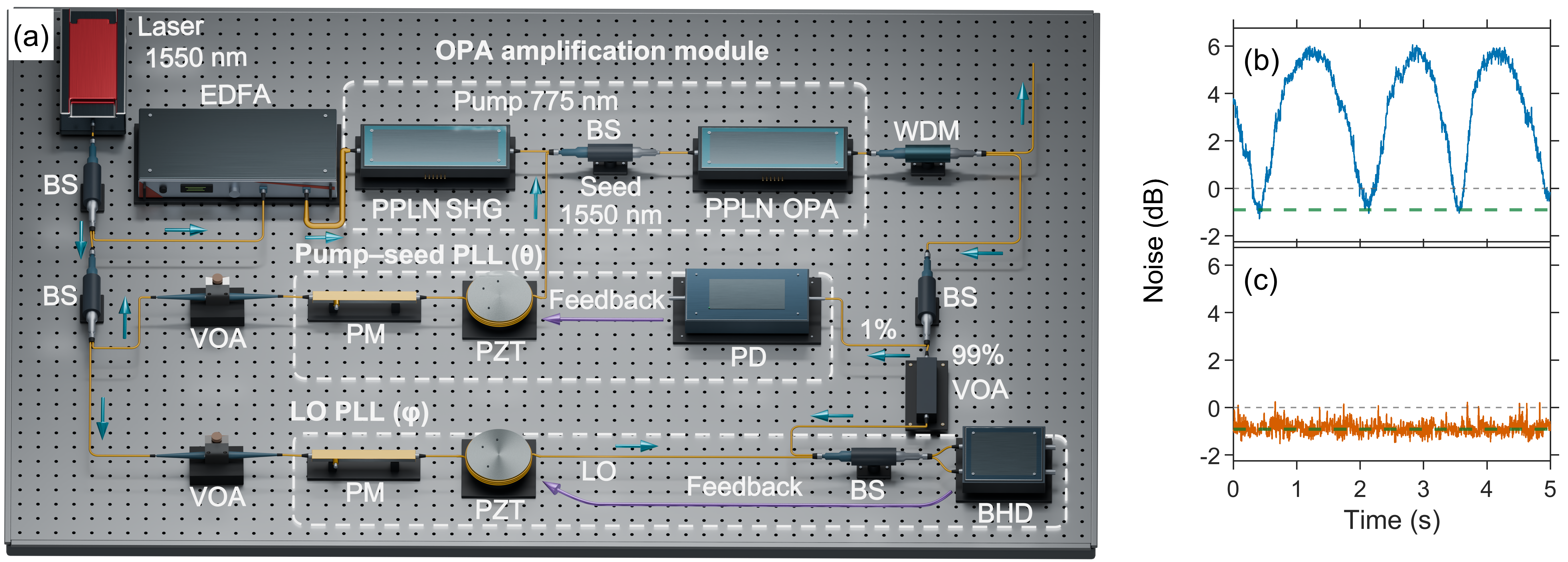}
  \caption{Optical setup and squeezing characterization.
  (a) Optical setup. (b) Homodyne phase scan and (c) phase-locked
  quadrature noise measured with a spectrum analyzer in zero-span
  mode at 10~MHz. Electronic noise was subtracted in linear power
  before normalization to the electronic-noise-corrected shot-noise
  level. Gray dashed lines indicate shot noise (0~dB), and green
  dashed lines mark the measured receiver noise ($-0.91$~dB).
  EDFA, erbium-doped fiber amplifier; PPLN,
  periodically poled lithium niobate; SHG, second-harmonic generation;
  OPA, optical parametric amplifier; BS, beam splitter; WDM,
  wavelength-division multiplexer; VOA, variable optical attenuator;
  PM, phase modulator; PZT, piezoelectric actuator; PD, photodiode;
  PLL, phase-lock loop; LO, local oscillator; BHD, balanced homodyne detector.}
  \label{fig:experimental-setup}
\end{figure*}

\section{Experimental methods}
\subsection{Squeezed probe preparation}
In Fig.~\ref{fig:experimental-setup}(a), a common 1550-nm laser
supplies the pump, seed, and local oscillator (LO). The pump branch
uses an EDFA and a PPLN frequency-doubling waveguide to produce
775-nm light. A second PPLN waveguide serves as the optical
parametric amplifier (OPA) for the 1550-nm seed. A WDM rejects the
residual pump after the OPA. The pump--seed phase lock uses a 1\%
signal tap and a dither applied by the seed-path PM. It sets the
bright-state squeezing angle to $\theta=0$, aligning the squeezed
quadrature with the coherent displacement (see
Appendix~\ref{app:phase-locking}).

Before the loss step, the 10-MHz zero-span traces in
Figs.~\ref{fig:experimental-setup}(b) and \ref{fig:experimental-setup}(c)
show the quadrature noise during a phase scan and under phase lock, respectively.
After linear-power subtraction of electronic noise and normalization
to the corrected shot-noise level, the locked noise is 0.91~dB
below shot noise at the receiver. Correcting for approximately 42\%
optical loss from the OPA to the detector and 78\% quantum efficiency
gives an inferred source squeezing of 2.34~dB at the OPA output.
The inferred source squeezing levels in the $[9.5,10.5)$-MHz subband and the full
$[7.5,10.5)$-MHz analysis band agree. The band-integrated noise power used for detection includes
electronic noise.

\subsection{Loss step and balanced homodyne detection}
The remaining 99\% of the squeezed signal passes through the
voltage-controlled channel VOA. The magnitude of the 6-dB loss step was determined
by optical calibration before the experiment.
During acquisition, the applied control voltage and the homodyne voltage
were recorded synchronously.

The LO-path PM applies a separate phase dither at a different
frequency from the seed dither. The LO phase lock controls the relative
phase $\phi$ to select the squeezed quadrature (see
Appendix~\ref{app:phase-locking}). We digitize the balanced
homodyne detector's difference signal.

\subsection{Coherent probe and power matching}
The coherent probe is split off from the same 1550-nm laser and
passes through a separate VOA to match the squeezed probe's power
at the channel VOA input. Both probes share the channel VOA, LO
branch, balanced homodyne detector, and block timing.

To isolate the variance response identified by the model, we focus
on noise-only detection and use block mean voltage as a control,
since both probes exhibit comparable mean voltage shifts.

\subsection{Detection features and statistical protocol}
\begin{figure}[t]
  \centering
  \includegraphics[width=\columnwidth]{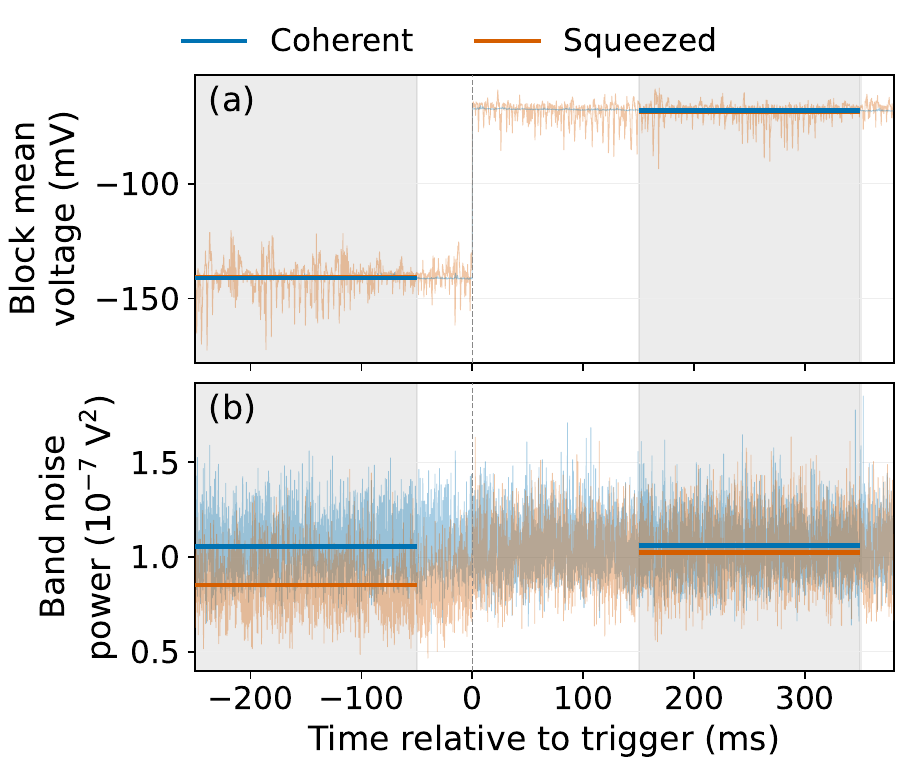}
  \caption{Representative homodyne records for the coherent and squeezed
  probes. (a) Block mean voltage. (b) Band-integrated noise power.
  Thick lines indicate averages over the shaded pre-change
  ($-250$ to $-50$~ms) and post-change ($+150$ to $+350$~ms) windows.
  The vertical dashed line marks the control-voltage trigger edge ($t=0$).
  The means nearly overlap in (a).}
  \label{fig:noise-and-mean}
\end{figure}

For each probe, we split 100 homodyne records acquired at approximately
50~MS/s into 30 training, 20 calibration, and 50 independent test records.
We divide each record from its first valid sample into consecutive
nonoverlapping 5000-sample blocks, each about 0.1~ms long, and timestamp
each block at its end.
All times are relative to the control-voltage trigger edge ($t=0$)
shown in Fig.~\ref{fig:noise-and-mean}.

The two CUSUM inputs are the block mean voltage and the natural
logarithm of the band-integrated noise power over $9.5\le f<10.5$~MHz.
This power includes electronic noise. For each probe and feature,
separate Gaussian models fitted on training records supply the block
log-likelihood ratios (LLRs). See Appendix~\ref{app:processing} for
spectral normalization and likelihood fitting.

We train the models on pre-change blocks from $-250$ to $-50$~ms
and post-change blocks from $+150$ to $+380$~ms.
For each detector, we take the maximum of the CUSUM statistic $G_k$
over the 200-ms pre-change window ($-250$ to $-50$~ms) in each
calibration record. We set the threshold $h$ to the second-largest
of these 20 maxima.

Each test record has a 150-ms detection window starting at the trigger.
In each calibration and detection window, $G_k$ starts at zero and
accumulates block LLRs, resetting to zero if the sum becomes negative.
We measure delay from the trigger to the end of the first block
satisfying $G_k>h$.

\subsection{Squeezed-state bandwidth experiment}
All three noise-only detectors are evaluated on the same 100 squeezed-state
records with the same 5000-point blocks, Hann window, and power-spectral
normalization. Let $P_8$, $P_9$, and $P_{10}$ be the measured powers in
the half-open bands $[7.5,8.5)$, $[8.5,9.5)$, and $[9.5,10.5)$~MHz.
The inputs are $\ln P_{10}$ for the single subband,
$(\ln P_8,\ln P_9,\ln P_{10})^{\mathsf T}$ for the joint-subband detector,
and $\ln(P_8+P_9+P_{10})$ for the full band. Powers are expressed in
$\mathrm{V}^2$ and include electronic noise.

All three detectors share the same data split and calibration rule.
The joint-subband model retains the full covariance (see
Appendix~\ref{app:processing}).

\section{Results}
\subsection{Coherent and squeezed probes at a 6-dB loss step}
Figure~\ref{fig:noise-and-mean} shows similar mean voltage shifts but a
larger noise-power increase for the squeezed probe, consistent with vacuum
noise entering through the loss channel and degrading the squeezing.
Residual phase noise from either lock may contribute to the squeezed
probe's larger block-to-block voltage fluctuations.

\begin{figure}[t]
  \centering
  \includegraphics[width=\columnwidth]{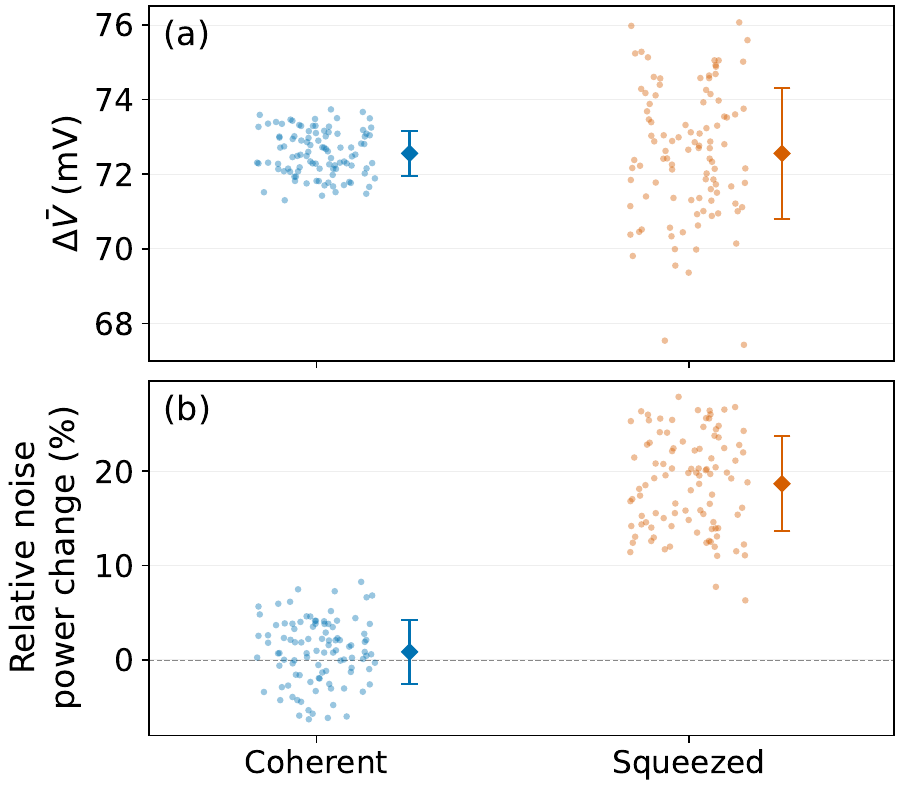}
  \caption{Record-by-record changes between the shaded windows in
  Fig.~\ref{fig:noise-and-mean}. (a) Mean voltage shift
  $\Delta\bar V=\bar V_{\rm post}-\bar V_{\rm pre}$.
  (b) Relative change in band-integrated noise power $100(P_{\rm post}/P_{\rm pre}-1)\%$.
  Each dot represents one record (100 per probe), with horizontal jitter
  for visibility. Diamonds and error bars show the mean and one sample
  standard deviation, respectively. The dashed line marks zero change.}
  \label{fig:steady-comparison}
\end{figure}

The mean voltage shifts are $(72.56\pm0.61)$ and $(72.56\pm1.75)$~mV
for the coherent and squeezed probes, respectively
(Fig.~\ref{fig:steady-comparison}(a)). The larger spread for the
squeezed probe may reflect phase fluctuations in both locking loops
exacerbated by the loss step. The corresponding noise-power changes
are $(0.85\pm3.40)\%$ and $(18.68\pm5.04)\%$
(Fig.~\ref{fig:steady-comparison}(b)). All uncertainties denote
sample standard deviations.

\begin{figure}[t]
  \centering
  \includegraphics[width=\columnwidth]{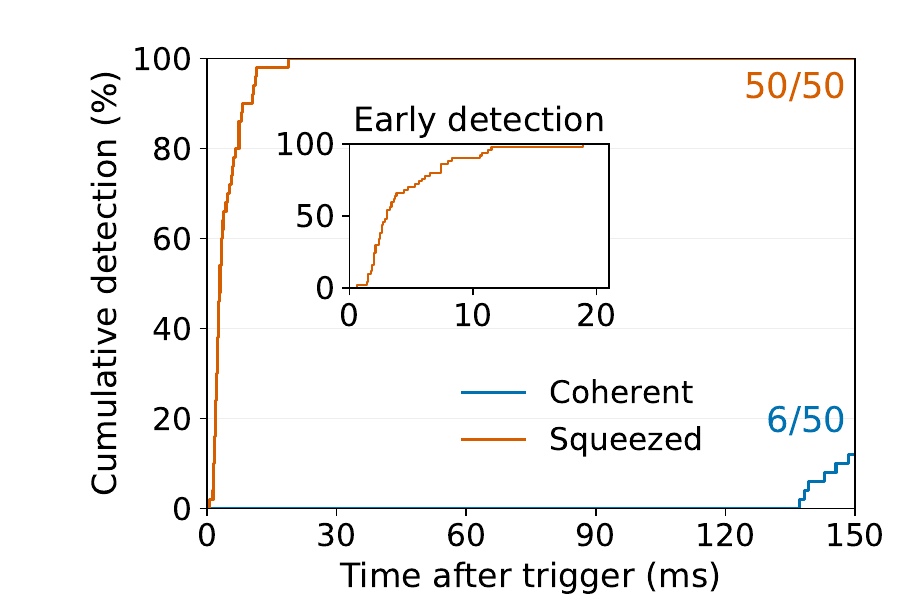}
  \caption{Cumulative fraction of all 50 test records per probe that have
  crossed their calibrated 1-MHz noise-only CUSUM threshold, timed from
  the control-voltage trigger edge. The inset enlarges the first 20~ms.}
  \label{fig:cusum-comparison}
\end{figure}

With calibrated zero thresholds, both mean-voltage CUSUMs alarm on the
first block in every test record. For the squeezed probe, adding noise
power to mean voltage yields a predicted asymptotic delay reduction of
about 5\%, unresolved at our update interval (Appendix~\ref{app:joint-gain}).
At 1~MHz, the noise-only CUSUM detects all 50 squeezed-probe loss steps
within 18.9~ms each, versus 6 of 50 coherent-probe steps within their 150-ms
windows (Fig.~\ref{fig:cusum-comparison}). Mean alarm times, assigning
150~ms to nonalarms, are 149.04~ms for the coherent probe (a lower bound)
and 4.39~ms for the squeezed probe. The respective noise-only thresholds,
7.66 and 12.61, each yield one false alarm in 20 calibration windows (5\%).

\subsection{Further delay reduction at fixed squeezing}
\begin{figure}[t]
  \centering
  \includegraphics[width=\columnwidth]{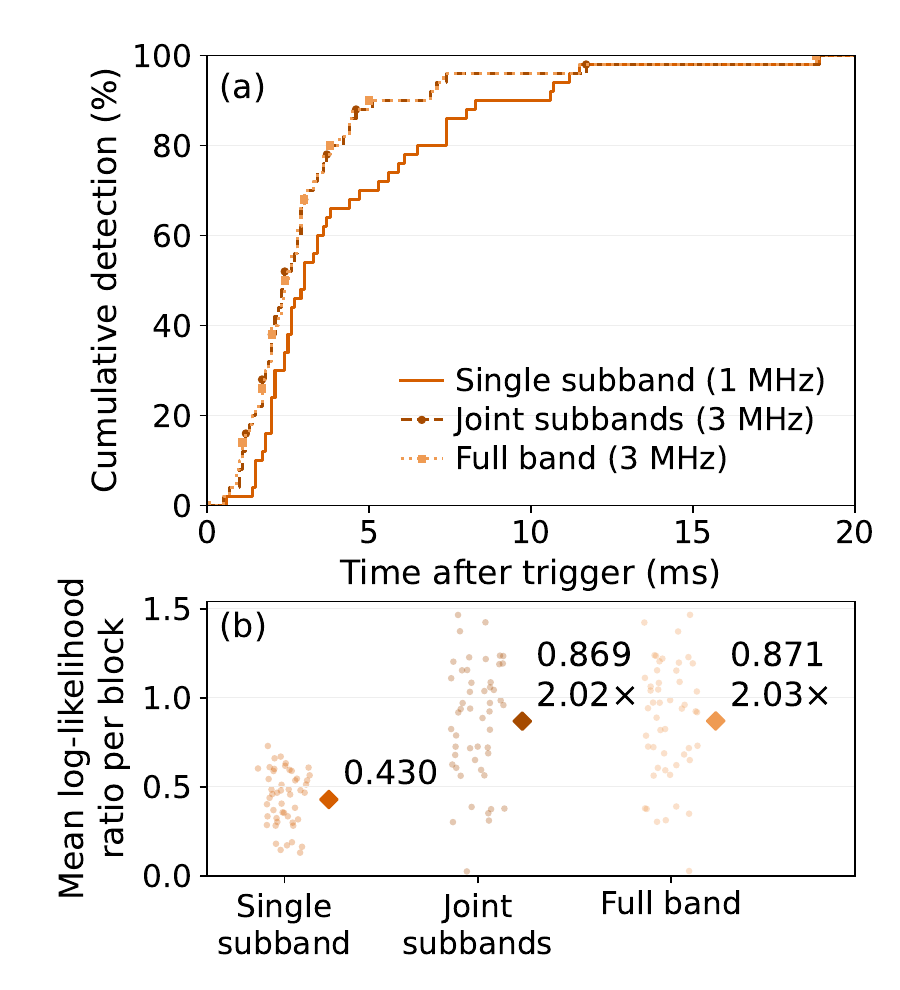}
  \caption{Effect of analysis bandwidth on noise-only detection
  for the same 50 squeezed-probe test records.
  (a) Cumulative fraction of records that have first crossed their
  calibrated threshold, timed from the control-voltage trigger edge.
  (b) Dots show the mean block LLR before CUSUM accumulation for each
  record over 0--150~ms after the trigger. Diamonds give group means
  and ratios relative to the 1-MHz subband.}
  \label{fig:bandwidth-cusum}
\end{figure}

Having observed faster noise-only detection with squeezing at 1~MHz,
we next test whether widening the analysis band can further shorten
the delay at fixed squeezing, as suggested by Eq.~(\ref{eq:bandwidth-delay}).
In Fig.~\ref{fig:bandwidth-cusum}, all three noise-only CUSUMs alarm
within the 150-ms window of every squeezed-probe test record ($n=50$).
The single-subband, joint-subband, and full-band thresholds are
12.61, 17.64, and 17.40, respectively, each yielding one false alarm
in 20 calibration windows (5\%).

Increasing the analysis bandwidth from 1 to 3~MHz reduces the mean delay
from 4.39~ms to 3.21~ms (26.8\% reduction) and 3.19~ms (27.3\% reduction)
for joint-subband and full-band detection, respectively.
The full-window mean block LLR approximately doubles from 0.430 to
0.869 and 0.871, respectively (Fig.~\ref{fig:bandwidth-cusum}(b)).
A near doubling of the full-window mean LLR need not halve the
detection delay because the alarm depends on the first threshold
crossing, while the mean also includes post-alarm blocks. The
inverse-information scaling of Eq.~(\ref{eq:asymptotic-delay}) applies
asymptotically at matched pre-change average run length.

The fitted covariances reveal correlations among subband log powers,
possibly because residual homodyne phase fluctuations mix squeezed
and antisqueezed quadratures across all three subbands.
These correlations and frequency-dependent loss sensitivity may explain
why tripling the bandwidth only approximately doubles the mean block LLR.

The two 3-MHz detectors yield comparable mean delays, differing by
only 0.02~ms, in qualitative agreement with the information-rate
argument underlying Eq.~(\ref{eq:partition}).

\section{Conclusion}
Readily attainable squeezing can accelerate optical loss change detection.
For 2.34~dB of source squeezing, the ideal homodyne model predicts
about 19\% shorter asymptotic delay than for an equal-energy coherent
probe at matched false-alarm constraints. Experimentally, we isolate
the information carried by sub-shot-noise quadrature fluctuations.
At matched incident power and with the same threshold calibration rule,
the 1-MHz noise-only CUSUM raises an alarm within 18.9~ms of the loss
step in each of the 50 squeezed-probe test records. Only 6 of 50
coherent-probe records yield alarms within their respective 150-ms windows.

At fixed source squeezing, widening the analysis bandwidth from 1 to
3~MHz further reduces the mean noise-only detection delay by about 27\%.
Thus, faster detection is possible not only by increasing the squeezing
level but also by using more of the available squeezing spectrum.

\textit{Note added.} Squeezing-enhanced optical loss change detection
has been independently demonstrated using a different experimental
approach in Ref.~\cite{Kao2026}.

\section*{Acknowledgments}
This work is supported by National Natural Science Foundation of China [Grant No. 62571316, 61971276], Quantum Science and Technology-National Science and Technology Major Project (Grant No. 2021ZD0300703), Shanghai Municipal Science and Technology Major Project (Grant No. 2019SHZDZX01), Natural Science Foundation of Shanghai (Grant No. 25ZR1402251), and Cultivation Project of Shanghai Research Center for Quantum Sciences (Grant No. LZPY2024).

\section*{Data availability}
Data underlying the results presented in this paper are not publicly available at this time but may be obtained from the authors upon reasonable request.

\clearpage
\appendix
\section{Homodyne model and quickest detection}
\label{app:homodyne}
At an unknown sample index $n_c$, the effective transmittance drops
from $\eta_1$ to $\eta_2$, including fixed optical and detection losses.
Each input mode $\hat D(\alpha)\hat S(r)|0\rangle$ contains
$N=|\alpha|^2$ displacement photons and $N_a=\sinh^2r$ squeezing photons
on average. The source squeezing $S$ in dB satisfies
$10^{-S/10}=e^{-2r}$. For real $\alpha$ along the squeezed quadrature, pure loss
mixes in vacuum. In units of the vacuum standard deviation, the
homodyne outcome is
\begin{equation}
  \begin{gathered}
    X_i\sim\mathcal N(\mu_j,v_j),\qquad
    \mu_j=2\sqrt{\eta_j}\,\alpha,\\
    v_j=1+\eta_j(e^{-2r}-1).
  \end{gathered}
  \label{eq:gaussian-model}
\end{equation}
For $P_j=\mathcal N(\mu_j,v_j)$ the single-sample LLR is
\begin{equation}
  \ell(x)=\frac{1}{2}\ln\!\frac{v_1}{v_2}
  +\frac{(x-\mu_1)^2}{2v_1}-\frac{(x-\mu_2)^2}{2v_2}.
  \label{eq:llr}
\end{equation}
The one-sided CUSUM statistic and stopping time are
\begin{equation}
  \begin{gathered}
    G_k=\max\!\left[0,G_{k-1}+\ell(X_k)\right],\qquad G_0=0,\\
    n_d=\inf\{k:G_k>h\},
  \end{gathered}
  \label{eq:cusum}
\end{equation}
The pre-change average run length is $\gamma=\mathbb E_\infty[n_d]$.
The post-change relative entropy is
\begin{align}
  D_{\mathrm{sq}}&=D[P_2\Vert P_1] \nonumber\\
  &=\frac{1}{2}\left[
  \frac{v_2}{v_1}-1-\ln\!\left(\frac{v_2}{v_1}\right)
  +\frac{(\mu_2-\mu_1)^2}{v_1}\right].
  \label{eq:relative-entropy}
\end{align}
For independent observations as $\gamma\to\infty$,
\begin{equation}
  \tau_{\min}\sim\frac{\ln\gamma}{D[P_2\Vert P_1]},
  \label{eq:asymptotic-delay}
\end{equation}
At equal energy \cite{Guha2025}, the coherent probe has amplitude
$\sqrt{N+N_a}$ and unit variance, giving
\begin{equation}
  D_{\mathrm{coh}}=2(N+N_a)
  \left(\sqrt{\eta_2}-\sqrt{\eta_1}\right)^2.
  \label{eq:coherent-reference}
\end{equation}

\subsection{Predicted delay reduction with squeezing}
At matched large $\gamma$ and equal mean photon number
$\bar n=N+N_a$ per mode, the fractional delay reduction is
$R=1-D_{\rm coh}/D_{\rm sq}$. For fixed squeezing and a fixed nonzero
loss step, the variance term in $D_{\rm sq}$ is constant while the
mean term scales as $\bar n-N_a$. Hence
\[
  \lim_{\bar n\to\infty}R=1-v_1=\eta_1(1-10^{-S/10}).
\]
Unlike the absolute delay, this limiting gain is independent of step size.

\begin{figure}[t]
  \centering
  \includegraphics[width=\columnwidth]{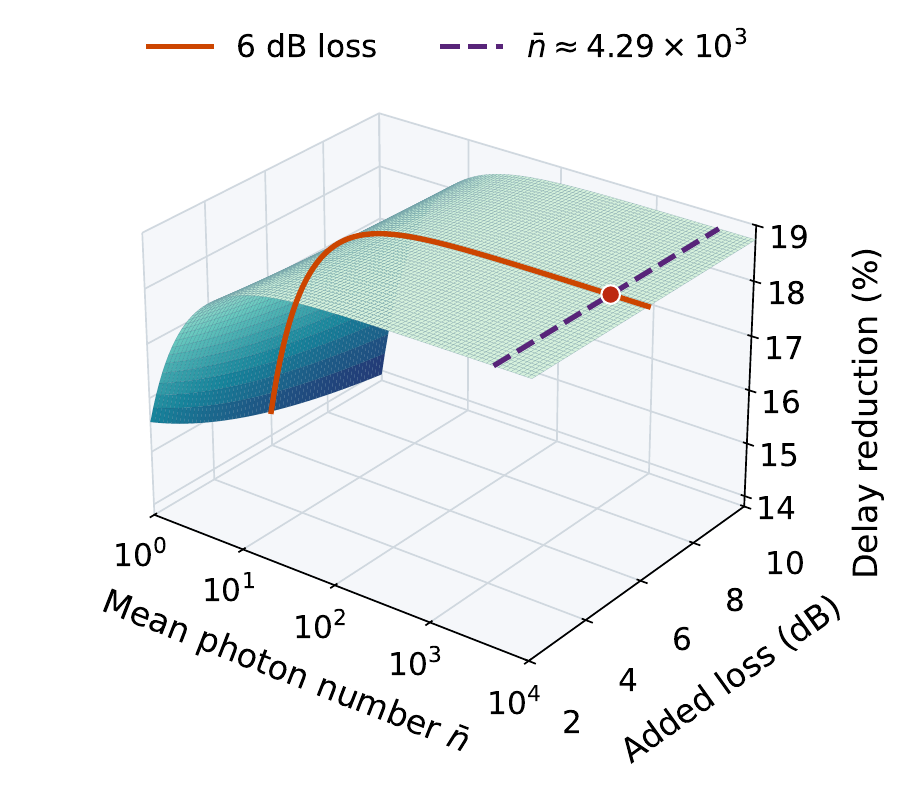}
  \caption{Predicted delay reduction relative to an equal-energy
  coherent probe for 2.34-dB source squeezing and $\eta_1=0.45$.
  Cuts at 6-dB added loss (solid orange) and $\bar n\simeq4.29\times10^3$
  (dashed purple) intersect at $R=18.74\%$ (red dot).}
  \label{fig:photon-surface}
\end{figure}

Normalizing the measured pre-change homodyne mean by the shot-noise
standard deviation gives $\mu_1$. Correcting for initial loss gives
$|\alpha|=|\mu_1|/(2\sqrt{\eta_1})\simeq65.5$ at the source, or
$\bar n\simeq4.29\times10^3$. Figure~\ref{fig:photon-surface} models
full homodyne outcomes, not the experimental noise-only statistic.

\subsection{Noise-only relative entropy}
\begin{figure}[t]
  \centering
  \includegraphics[width=\columnwidth]{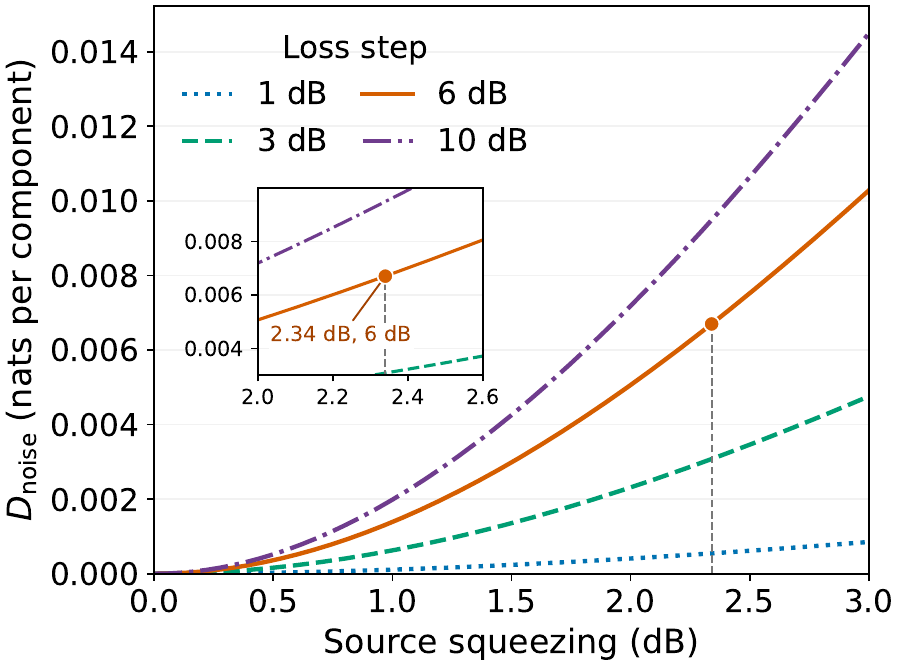}
  \caption{Noise-based relative entropy versus source squeezing at
  $\eta_1=0.45$. The dot marks the prediction for $S=2.34$~dB and 6-dB
  added loss ($6.70\times10^{-3}$ nat per real component). Inset: enlarged view.}
  \label{fig:squeezing-loss-kl}
\end{figure}

For source squeezing $S$ and added loss $A$ in dB,
$v_1=1-\eta_1(1-10^{-S/10})$ and $v_2=av_1+1-a$, with $a=10^{-A/10}$.
Writing $\delta=v_2/v_1-1=(1-a)(1-v_1)/v_1$, the zero-mean
case of Eq.~(\ref{eq:relative-entropy}) gives, per real component,
\[
 D_{\rm noise}=\tfrac12[\delta-\ln(1+\delta)]
\]
This vanishes for coherent probes and increases with squeezing and
added loss (Fig.~\ref{fig:squeezing-loss-kl}). For small changes,
$D_{\rm noise}\simeq\delta^2/4$.

For $S=2.34$~dB at 10~MHz, $\eta_1=0.45$, and a 6-dB loss step, the predicted
noise increase is 17.3\%, versus 22.6\% from the measured mean band
powers after electronic-noise subtraction. The step may perturb the
phase lock, mixing in antisqueezed noise.

\subsection{Predicted delay gain from joint detection}
\label{app:joint-gain}
We fit bivariate Gaussians to block mean voltage $U$ and log noise
power $Z$ (1~MHz) in the pre- and post-change training time intervals
of all 100 squeezed-probe records. The joint fits and their $U$
marginals give $D_{U,Z}=43.100$ and $D_U=40.786$ nats per block.
Their difference is the conditional information from $Z$ given $U$.
For independent blocks at matched large $\gamma$, the predicted
delay reduction is $1-D_U/D_{U,Z}=5.37\%$ for the same probe,
not a measured gain.

\section{Spectral processing and likelihood fits}
\label{app:processing}
After subtracting each block mean, we apply a periodic Hann window
and a 5000-point FFT. We divide the squared FFT magnitudes by the
sampling rate times the sum of squared window weights, double interior
positive-frequency bins, and integrate over each band using the bin spacing.

We standardize each feature using its pre-change training mean and
standard deviation. Gaussian fits with means $\mathbf m_j$ and full
covariances $\mathbf C_j$ for the pre- ($j=0$) and post-change ($j=1$)
regimes remain fixed during calibration and testing. For standardized
block features $\mathbf y_k$ and $\mathbf r_j=\mathbf y_k-\mathbf m_j$,
the LLR is
\begin{align}
 \ell_k={}&\tfrac12\ln\frac{|\mathbf C_0|}{|\mathbf C_1|}
 +\tfrac12\mathbf r_0^{\mathsf T}\mathbf C_0^{-1}\mathbf r_0
 \nonumber\\
 &-\tfrac12\mathbf r_1^{\mathsf T}\mathbf C_1^{-1}\mathbf r_1 .
\end{align}
The single-subband and full-band detectors use the scalar form.

\newpage
\section{Phase locking}
\label{app:phase-locking}
For pump and seed phases $\phi_p$ and $\phi_s$, the undepleted-pump
OPA power gain is
\begin{equation}
 g(\psi)=\cosh(2r)+\sinh(2r)\cos\psi,\qquad
 \psi=\phi_p-2\phi_s ,
\end{equation}
The seed-path PM dithers the phase at $\Omega_s$. Demodulating the
tapped output power yields an error proportional to $\sin\psi$.
The seed-path PZT locks to minimum gain ($\psi=\pi$), aligning the
displacement with the squeezed quadrature ($\theta=0$).

The LO-path PM applies a distinct dither at $\Omega_{\rm LO}\ne\Omega_s$.
For mean homodyne voltage $A\cos\phi$, demodulation at $\Omega_{\rm LO}$
gives $e_{\rm LO}\propto A\beta_{\rm LO}\sin\phi$ to first order in
dither amplitude $\beta_{\rm LO}$. The LO-path PZT locks to a voltage
extremum ($\phi=0\bmod\pi$), using the displacement as the phase
reference for the squeezed quadrature.

\clearpage
\begingroup\small
\bibliography{main}

@article{Guha2025,
  author  = {Guha, Saikat and John, Tiju Cherian and Gong, Zihao and Basu, Prithwish},
  title   = {Quantum-Enhanced Quickest Change Detection of Transmission Loss},
  journal = {Physical Review Letters},
  volume  = {135},
  pages   = {210801},
  year    = {2025},
  doi     = {10.1103/czg5-3y3d}
}

@article{Page1954,
  author  = {Page, E. S.},
  title   = {Continuous Inspection Schemes},
  journal = {Biometrika},
  volume  = {41},
  number  = {1/2},
  pages   = {100--115},
  year    = {1954},
  doi     = {10.1093/biomet/41.1-2.100}
}

@article{Lorden1971,
  author  = {Lorden, Gary},
  title   = {Procedures for Reacting to a Change in Distribution},
  journal = {The Annals of Mathematical Statistics},
  volume  = {42},
  number  = {6},
  pages   = {1897--1908},
  year    = {1971},
  doi     = {10.1214/aoms/1177693055}
}

@article{Caves1981,
  author  = {Caves, Carlton M.},
  title   = {Quantum-Mechanical Noise in an Interferometer},
  journal = {Physical Review D},
  volume  = {23},
  pages   = {1693--1708},
  year    = {1981},
  doi     = {10.1103/PhysRevD.23.1693}
}

@article{Monras2007,
  author  = {Monras, Alex and Paris, Matteo G. A.},
  title   = {Optimal Quantum Estimation of Loss in Bosonic Channels},
  journal = {Physical Review Letters},
  volume  = {98},
  pages   = {160401},
  year    = {2007},
  doi     = {10.1103/PhysRevLett.98.160401}
}

@article{Gong2023,
  author  = {Gong, Zihao and Rodriguez, N. and Gagatsos, Christos N. and Guha, Saikat and Bash, Boulat A.},
  title   = {Quantum-Enhanced Transmittance Sensing},
  journal = {IEEE Journal of Selected Topics in Signal Processing},
  volume  = {17},
  number  = {2},
  pages   = {473--490},
  year    = {2023},
  doi     = {10.1109/JSTSP.2022.3222680}
}

@article{Yu2018,
  author  = {Yu, S. and Huang, C.-J. and Tang, J.-S. and Jia, Z.-A. and Wang, Y.-T. and Ke, Z.-J. and Liu, W. and Liu, X. and Zhou, Z.-Q. and Cheng, Z.-D. and Xu, J.-S. and Wu, Y.-C. and Zhao, Y.-Y. and Xiang, G.-Y. and Li, C.-F. and Guo, G.-C. and Sent{\'i}s, G. and Mu{\~n}oz-Tapia, R.},
  title   = {Experimentally detecting a quantum change point via the Bayesian inference},
  journal = {Physical Review A},
  volume  = {98},
  pages   = {040301(R)},
  year    = {2018},
  doi     = {10.1103/PhysRevA.98.040301}
}

@article{Fok2011,
  author  = {Fok, Mable P. and Wang, Zhexing and Deng, Yanhua and Prucnal, Paul R.},
  title   = {Optical Layer Security in Fiber-Optic Networks},
  journal = {IEEE Transactions on Information Forensics and Security},
  volume  = {6},
  number  = {3},
  pages   = {725--736},
  year    = {2011},
  doi     = {10.1109/TIFS.2011.2141990}
}

@article{Shim2012,
  author  = {Shim, H. K. and Cho, K. Y. and Takushima, Y. and Chung, Y. C.},
  title   = {Correlation-Based {OTDR} for In-Service Monitoring of 64-Split {TDM PON}},
  journal = {Optics Express},
  volume  = {20},
  number  = {5},
  pages   = {4921--4926},
  year    = {2012},
  doi     = {10.1364/OE.20.004921}
}

@article{GongAlarm2020,
  author  = {Gong, Yupeng and Kumar, Rupesh and Wonfor, Adrian and Ren, Shengjun and Penty, Richard V. and White, Ian H.},
  title   = {Secure Optical Communication Using a Quantum Alarm},
  journal = {Light: Science \& Applications},
  volume  = {9},
  pages   = {170},
  year    = {2020},
  doi     = {10.1038/s41377-020-00409-1}
}

@article{Pollak1985,
  author  = {Pollak, Moshe},
  title   = {Optimal Detection of a Change in Distribution},
  journal = {The Annals of Statistics},
  volume  = {13},
  number  = {1},
  pages   = {206--227},
  year    = {1985},
  doi     = {10.1214/aos/1176346587}
}

@article{Moustakides1986,
  author  = {Moustakides, George V.},
  title   = {Optimal Stopping Times for Detecting Changes in Distributions},
  journal = {The Annals of Statistics},
  volume  = {14},
  number  = {4},
  pages   = {1379--1387},
  year    = {1986},
  doi     = {10.1214/aos/1176350164}
}

@article{Adesso2009,
  author  = {Adesso, Gerardo and Dell'Anno, Fabrizio and De Siena, Silvio and Illuminati, Fabrizio and Souza, L. A. M.},
  title   = {Optimal Estimation of Losses at the Ultimate Quantum Limit with Non-Gaussian States},
  journal = {Physical Review A},
  volume  = {79},
  pages   = {040305(R)},
  year    = {2009},
  doi     = {10.1103/PhysRevA.79.040305}
}

@article{Invernizzi2011,
  author  = {Invernizzi, Carmen and Paris, Matteo G. A. and Pirandola, Stefano},
  title   = {Optimal Detection of Losses by Thermal Probes},
  journal = {Physical Review A},
  volume  = {84},
  pages   = {022334},
  year    = {2011},
  doi     = {10.1103/PhysRevA.84.022334}
}

@article{Nair2018,
  author  = {Nair, Ranjith},
  title   = {Quantum-Limited Loss Sensing: Multiparameter Estimation and {Bures} Distance between Loss Channels},
  journal = {Physical Review Letters},
  volume  = {121},
  pages   = {230801},
  year    = {2018},
  doi     = {10.1103/PhysRevLett.121.230801}
}

@article{Pirandola2011,
  author  = {Pirandola, Stefano},
  title   = {Quantum Reading of a Classical Digital Memory},
  journal = {Physical Review Letters},
  volume  = {106},
  pages   = {090504},
  year    = {2011},
  doi     = {10.1103/PhysRevLett.106.090504}
}

@article{Xiao1987,
  author  = {Xiao, Min and Wu, Ling-An and Kimble, H. J.},
  title   = {Precision Measurement beyond the Shot-Noise Limit},
  journal = {Physical Review Letters},
  volume  = {59},
  pages   = {278--281},
  year    = {1987},
  doi     = {10.1103/PhysRevLett.59.278}
}

@article{Vahlbruch2016,
  author  = {Vahlbruch, Henning and Mehmet, Moritz and Danzmann, Karsten and Schnabel, Roman},
  title   = {Detection of 15 dB Squeezed States of Light and Their Application for the Absolute Calibration of Photoelectric Quantum Efficiency},
  journal = {Physical Review Letters},
  volume  = {117},
  pages   = {110801},
  year    = {2016},
  doi     = {10.1103/PhysRevLett.117.110801}
}

@article{Aasi2013,
  author  = {{The LIGO Scientific Collaboration}},
  title   = {Enhanced Sensitivity of the {LIGO} Gravitational Wave Detector by Using Squeezed States of Light},
  journal = {Nature Photonics},
  volume  = {7},
  pages   = {613--619},
  year    = {2013},
  doi     = {10.1038/nphoton.2013.177}
}

@article{Breitenbach1997,
  author  = {Breitenbach, G. and Schiller, S. and Mlynek, J.},
  title   = {Measurement of the Quantum States of Squeezed Light},
  journal = {Nature},
  volume  = {387},
  pages   = {471--475},
  year    = {1997},
  doi     = {10.1038/387471a0}
}

@article{Sentis2017,
  author  = {Sent{\'i}s, Gael and Calsamiglia, John and Mu{\~n}oz-Tapia, Ramon},
  title   = {Exact Identification of a Quantum Change Point},
  journal = {Physical Review Letters},
  volume  = {119},
  pages   = {140506},
  year    = {2017},
  doi     = {10.1103/PhysRevLett.119.140506}
}

@article{Sentis2018,
  author  = {Sent{\'i}s, Gael and Mart{\'i}nez-Vargas, Esteban and Mu{\~n}oz-Tapia, Ramon},
  title   = {Online Strategies for Exactly Identifying a Quantum Change Point},
  journal = {Physical Review A},
  volume  = {98},
  pages   = {052305},
  year    = {2018},
  doi     = {10.1103/PhysRevA.98.052305}
}

@article{Fanizza2023,
  author  = {Fanizza, Marco and Hirche, Christoph and Calsamiglia, John},
  title   = {Ultimate Limits for Quickest Quantum Change-Point Detection},
  journal = {Physical Review Letters},
  volume  = {131},
  pages   = {020602},
  year    = {2023},
  doi     = {10.1103/PhysRevLett.131.020602}
}

@inproceedings{John2025,
  author        = {John, Tiju Cherian and Gagatsos, Christos N. and Bash, Boulat A.},
  title         = {Fundamental Limits of Quickest Change-Point Detection with Continuous-Variable Quantum States},
  booktitle     = {2025 IEEE Information Theory Workshop (ITW)},
  year          = {2025},
  doi           = {10.1109/ITW62417.2025.11240316}
}

@inproceedings{Zheng2025,
  author        = {Zheng, Yufei and Chen, Yu-Zhen Janice and Basu, Prithwish and Towsley, Don},
  title         = {A Quantum Speedup in Localizing Transmission Loss Change in Optical Networks},
  booktitle     = {2025 IEEE International Conference on Quantum Computing and Engineering (QCE)},
  pages         = {958--968},
  year          = {2025},
  doi           = {10.1109/QCE65121.2025.00107}
}

@misc{Kao2026,
  author = {Kao, Yung-Cheng and Pal, Siddharth and Forencich, Alex and Cirimelli-Low, Dylan and Cui, Chaohan and Postlewaite, Jack and Chen, Pao-Kang and Alic, Nicola and Guha, Saikat and Basu, Prithwish and Fan, Linran},
  title = {Quantum-enhanced physical-layer threat detection in metropolitan-scale fiber networks},
  year = {2026},
  note = {\href{https://arxiv.org/abs/2607.10799}{arXiv:2607.10799 [quant-ph]}},
  archivePrefix = {arXiv},
  primaryClass = {quant-ph}
}

@inproceedings{Medard1998,
  author = {M{\'e}dard, Muriel and Chinn, Stephen R. and Saengudomlert, Poompat},
  title = {Attack detection in all-optical networks},
  booktitle = {Optical Fiber Communication Conference},
  pages = {ThD4},
  year = {1998}
}

@article{Page1957,
  author = {Page, E. S.},
  title = {On problems in which a change in a parameter occurs at an unknown point},
  journal = {Biometrika},
  volume = {44},
  pages = {248--252},
  year = {1957},
  doi = {10.1093/biomet/44.1-2.248}
}

@article{GongGuha2025,
  author = {Gong, Zihao and Guha, Saikat},
  title = {Quantum-enhanced change detection and joint communication detection},
  journal = {Phys. Rev. A},
  volume = {112},
  pages = {032604},
  year = {2025},
  doi = {10.1103/fpc3-lmql}
}

@article{Wu1986,
  author = {Wu, Ling-An and Kimble, H. J. and Hall, J. L. and Wu, Huifa},
  title = {Generation of squeezed states by parametric down conversion},
  journal = {Phys. Rev. Lett.},
  volume = {57},
  pages = {2520--2523},
  year = {1986},
  doi = {10.1103/PhysRevLett.57.2520}
}

@article{Moreau2017,
  author = {Moreau, Paul-Antoine and Sabines-Chesterking, Javier and Whittaker, Rebecca and Joshi, Siddarth K. and Birchall, Patrick M. and McMillan, Alex E. and Rarity, John G. and Matthews, Jonathan C. F.},
  title = {Demonstrating an absolute quantum advantage in direct absorption measurement},
  journal = {Sci. Rep.},
  volume = {7},
  pages = {6256},
  year = {2017},
  doi = {10.1038/s41598-017-06545-w}
}

@article{Ortolano2021,
  author = {Ortolano, Giuseppe and Losero, Elena and Pirandola, Stefano and Genovese, Marco and Ruo-Berchera, Ivano},
  title = {Experimental quantum reading with photon counting},
  journal = {Sci. Adv.},
  volume = {7},
  pages = {eabc7796},
  year = {2021},
  doi = {10.1126/sciadv.abc7796}
}
\endgroup
\end{document}